\documentclass[final,5p,times,number,sort&compress]{elsarticle}
\usepackage{amsmath,amssymb,mathtools}
\usepackage{graphicx,booktabs,microtype}
\usepackage[colorlinks=true,citecolor=blue,linkcolor=blue,urlcolor=blue]{hyperref}
\journal{Physics Letters B}

\newcommand{\dd}{\mathrm{d}}
\newcommand{\ee}{\mathrm{e}}
\newcommand{\Tr}{\operatorname{Tr}}
\newcommand{\eff}{\mathrm{eff}}
\newcommand{\sub}{\mathrm{sub}}
\newcommand{\high}{\mathrm{high}}

\begin{document}
\begin{frontmatter}
\title{Unscreened Behavior from a Screened Potential:\\
Subtracted Thermal Wilson Lines in the Massless Schwinger Model}
\author[utokyo]{Kenji Fukushima}
\affiliation[utokyo]{organization={Department of Physics, The University of Tokyo},
  addressline={7-3-1 Hongo, Bunkyo-ku},
  city={Tokyo},
  postcode={113-0033},
  country={Japan}}
\begin{abstract}
We calculate the finite-temperature temporal Wilson-line correlator exactly
in the massless Schwinger model to study screening in Euclidean and real
time.  The static energy $E_0(r)$ is fully screened, whereas the first moment
of the full spectral function is given by the unscreened string energy
$g^2r/2$.  If we subtract the excited-state contribution to the zero-temperature
correlator, as in recent lattice-QCD analyses, the normalized first moment
becomes $E_0(r)$.  At a fixed positive Euclidean time before the thermal
midpoint, however, the effect of the subtraction decreases exponentially with
$r$, and the effective energy rises linearly with $r$ at large distances,
exceeding the bound imposed by spectral positivity.  A Gaussian
fit also yields a peak position that grows linearly with $r$, with a much
weaker temperature dependence than the width parameter.  Such a linear rise
after the subtraction does not in itself imply an unscreened real-time
potential.
\end{abstract}
\end{frontmatter}

\section{Introduction}
\label{sec:intro}

The phase diagram of strongly interacting matter composed of quarks and gluons, called the QCD (quantum chromodynamics) phase diagram, has been posing endless challenges in high-energy nuclear physics.  It is usually said that the high-temperature and low-density regime is well understood on the basis of data from lattice-QCD simulations and relativistic heavy-ion collisions.  In contrast, little is known about the properties of QCD matter in the high-density and low-temperature regime due to the notorious sign problem.  However, this conventional view of research on the QCD phase diagram is being revised by recent discussions about non-perturbative remnants in hot QCD matter above the critical temperature $T_{\rm c}$.  In particular, one of the most striking and controversial observations in lattice-QCD simulations is the unscreened potential in dynamical QCD even at $\sim 2T_{\rm c}$.

An energy extracted from a thermal Wilson-line correlator depends on which part of its spectrum is probed: the screened energy of a static source sector, the first spectral moment, a finite-Euclidean-time logarithmic slope, and the location of a real-time spectral peak need not agree.
The HotQCD analysis of Coulomb-gauge temporal Wilson lines reports almost no screening in a peak-based potential after a zero-temperature high-energy
subtraction~\cite{Bazavov:2023dci}.  A later quenched-QCD comparison finds
screening in unmodified correlators and a loss of apparent screening after a
related subtraction~\cite{Larsen:2024wgw}.  An unscreened potential above $T_{\rm c}$ would lend support to proposals that confining features survive
there: an intermediate stringy-fluid regime with approximate chiral spin
symmetry~\cite{Rohrhofer:2019qwq,Glozman:2022lda,Glozman:2024ded}, a state
of deconfined quarks with glueballs that remain confined, called spaghetti
of quarks with glueballs (SQGB)~\cite{Fujimoto:2025sxx}, and center-vortex
evidence for a separate deconfinement transition near $2T_{\rm c}$~\cite{Mickley:2024vkm}.  These findings motivate the following question: what precisely does this lattice-QCD prescription do when the correlator and its spectrum are known?

The massless Schwinger model is well suited to this question.
Bosonization shows that the only physical excitations are quanta
of a neutral massive scalar field.  Coleman et al.~\cite{Coleman:1975sm}
called the absence of free fermions from the asymptotic spectrum
``quark trapping.''  Yet vacuum polarization completely screens
static charges even at zero temperature~\cite{Iso:1990sm}.
Euclidean Wilson loops and thermal Polyakov-loop correlators are
known exactly~\cite{Gross:1995bp,Sachs:1991en}.  As in the massive
model~\cite{Korcyl:2012ub}, the Wilson-line operator has little
overlap with the ground state at large distances.

We study how exact vacuum subtraction affects the sign of the spectral function
and the real-time correlator.  With an exponentially small overlap
and a finite Euclidean time window, the fitted peak position can
differ substantially from the first moment.

\section{Exact Wilson-line correlators}
\label{sec:exact}

We first solve the Hamiltonian in the presence of external sources and
calculate the Wilson-line correlator in Euclidean and real time.  We then
distinguish the unscreened spectral moment from the screened ground-state
energy and show how the real-time potential depends on the order of limits.

\subsection{Hamiltonian with the Wilson-line source}
\label{sec:hamiltonian}

Bosonization gives a free scalar of mass $m_\gamma=g/\sqrt\pi$.
The Wilson lines at $x=0$ and $x=r$ shift the electric field to
$E_r = m_\gamma \phi + g\chi_r$, where $\chi_r(x)=1$ for $0\le x\le r$ and zero
otherwise, so the source-sector Hamiltonian is
\begin{equation}
  H_r = \frac{1}{2}\int_{-\infty}^{\infty} \dd x\,
  \bigl[ \Pi^2 + (\partial_x\phi)^2 + E_r^2 \bigr] \,.
 \label{eq:H}
\end{equation}
At $r=0$ we recover the free Hamiltonian $H_0$, with frequencies
$\omega_k=\sqrt{k^2+m_\gamma^2}$.  Taking a thermal ensemble of $H_0$ as the
initial state, we can write the Wilson-line correlator
as~\cite{Pisarski:2022cuo}
\begin{equation}
 C_\beta(\tau,r)=
 \frac{\Tr[\ee^{-(\beta-\tau)H_0}\ee^{-\tau H_r}]}
 {\Tr\ee^{-\beta H_0}}
 \qquad (0\leq\tau\leq\beta) \,.
 \label{eq:trace}
\end{equation}
We diagonalize $H_r$ by shifting the field by
$\bar{\phi} = -m_\gamma g K^{-1}\chi_r$, where $K=-\partial_x^2+m_\gamma^2$:
\begin{equation}
 H_r = H_0\big|_{\phi\to\phi-\bar\phi} + E_0 \,,
 \label{eq:shift}
\end{equation}
with the ground-state energy
\begin{equation}
 E_0 = \frac{g^2}{2}\int \dd x\, \chi_r^2
 - \frac{g^2m_\gamma^2}{2}\int \dd x\!\int \dd y\,
 \chi_r(x) K^{-1}(x,y) \chi_r(y)\,,
 \label{eq:E0_integ}
\end{equation}
where $K^{-1}(x,y)=\ee^{-m_\gamma|x-y|}/(2m_\gamma)$.  The source thus simply
displaces the oscillator modes without changing their frequencies.  In terms
of $a_k=(\omega_k\phi_k+i\Pi_k)/\sqrt{2\omega_k}$, the displacement of mode $k$ is
$\alpha_k=\sqrt{\omega_k/2}\,\bar\phi_k$, which defines the measure
\begin{equation}
 \dd\nu_r(k) = \frac{\dd k}{2\pi}\, |\alpha_k|^2 = \frac{\dd k}{2\pi}\,
 \frac{g^2m_\gamma^2(1-\cos kr)}{k^2(k^2+m_\gamma^2)^{3/2}} \,.
 \label{eq:nu}
\end{equation}
The occupation number of each mode of $H_r$ in the bare-string state follows
a Poisson distribution, with $\dd\nu_r(k)$ the mean number of quanta in
$\dd k$ and $N_r=\int\dd\nu_r(k)$ the total mean number.

\subsection{Euclidean and real-time correlators}
\label{sec:correlators}

The Gaussian trace~\eqref{eq:trace} can be evaluated exactly:
\begin{equation}
\begin{split}
 &\ln C_\beta(\tau,r) = -E_0\tau \\
 &\qquad +\int\dd\nu_r(k)\bigl[(1+n_k)(\ee^{-\omega_k\tau}-1)
 +n_k(\ee^{\omega_k\tau}-1)\bigr] \,,
\end{split}
 \label{eq:Cbeta}
\end{equation}
where $n_k=(\ee^{\beta\omega_k}-1)^{-1}$.
At $T=0$ (i.e., $\beta=\infty$), $n_k=0$, and
\begin{equation}
 C_\infty(\tau,r)=\exp\!\left[-E_0\tau+
 \int\dd\nu_r(k)(\ee^{-\omega_k\tau}-1)\right] \,.
 \label{eq:C0}
\end{equation}
The associated spectral function $\rho_\beta(\omega;r)$ is defined by
\begin{equation}
 C_\beta(\tau,r)=\int_{-\infty}^{\infty}\dd\omega\,\ee^{-\omega\tau}
 \rho_\beta(\omega;r) \,.
 \label{eq:rhodef}
\end{equation}
This is the full (greater-type) Lehmann spectral function, rather than the
spectral function of a commutator, and is positive by virtue of the Lehmann
representation of Eq.~\eqref{eq:trace}.  In addition to an elastic
$\delta$-function peak at the ground-state energy $E_0$, it contains continua
from the emission and absorption of any number of bosons, with intensities
$(1+n_k)\dd\nu_r(k)$ and $n_k\dd\nu_r(k)$, respectively.  We give the explicit
form in Appendix~\ref{app:spectral}.

Figure~\ref{fig:rho} shows $\rho_\beta(\omega;r)$ at $rm_\gamma=4$ and
$\beta m_\gamma=2$.  Since the number of bosons in the bare-string state is
Poisson distributed, we see a series of $n$-boson continua with thresholds
at $\omega=E_0+nm_\gamma$ ($n\in \mathbb{Z}^+$).  The envelope is centered
near the bare-string energy $g^2r/2$, which we will identify below with the
exact first moment.  The elastic $\delta$-function peak at the screened energy
$E_0$ has only a small weight, $Z_\beta=0.0041$ ($Z_0=\ee^{-N_r}=0.013$ at
$T=0$).  The absorption of thermal bosons gives spectral weight below $E_0$,
with the first threshold at $\omega=E_0-m_\gamma$.  This contribution is
suppressed by the detailed-balance factor $\ee^{-\beta(E_0-\omega)}$.  The
combination of emission and absorption gives rise to the narrow structure
around $E_0$.

\begin{figure}
 \centering
 \includegraphics[width=\columnwidth]{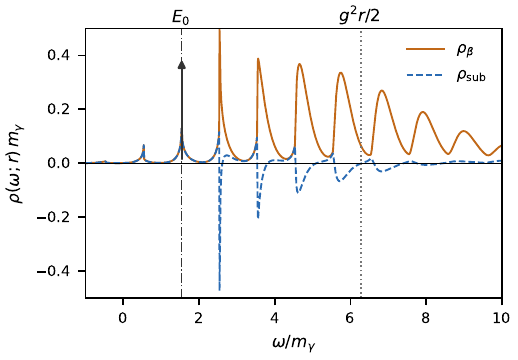}
 \caption{Exact spectral function $\rho_\beta(\omega;r)$ (solid) and the
 subtracted spectral function $\rho_{\sub}(\omega;r)$ of Eq.~\eqref{eq:rhosub}
 (dashed) at
 $rm_\gamma=4$ and $\beta m_\gamma=2$, with $m_\gamma=1$ and $g^2=\pi$, averaged
 over energy bins of width $\Delta\omega=0.01m_\gamma$ so that the threshold
 singularities have finite heights.  The arrow at $E_0$ (dash-dotted line)
 indicates the elastic peak common to both spectra, with weight
 $Z_\beta=0.0041$ (not to scale).  The dotted line marks the first moment $g^2r/2$ of $\rho_\beta$.}
 \label{fig:rho}
\end{figure}

The real-time correlator
$W_\beta(t,r)=\int\dd\omega\,\ee^{-i\omega t}\rho_\beta(\omega;r)$ follows by
analytic continuation of Eq.~\eqref{eq:Cbeta}.
We define the time-dependent potential by the logarithmic derivative
\begin{equation}
\begin{split}
 V_M(t,r) &= i\partial_t\ln W_\beta(t,r)\\
 & = E_0+\int\dd\nu_r\,\omega_k
 \bigl[(1+n_k)\ee^{-i\omega_k t}-n_k\ee^{i\omega_k t}\bigr] \,.
\end{split}
 \label{eq:VM}
\end{equation}
The real-time potential is defined in the limit $t\to\infty$.

\subsection{Spectral moments}
\label{sec:moments}

We obtain the moments of $\rho_\beta$ by differentiating $C_\beta$ at $\tau=0$.
The sum rule (see Appendix~\ref{app:derivation})
\begin{equation}
 \int\dd\nu_r(k)\,\omega_k = \frac{g^2r}{2} - E_0(r)
 \label{eq:sumrule}
\end{equation}
implies
\begin{equation}
 \int\dd\omega\,\rho_\beta(\omega;r)=1 \,,
 \qquad
 \int\dd\omega\,\omega\,\rho_\beta(\omega;r)=\frac{g^2r}{2}
 \label{eq:first}
\end{equation}
for any $\beta$.
The thermal contributions from emission and absorption cancel in the
first moment, which equals both the bare source term
$\langle H_r-H_0\rangle_\beta$ and $V_M(0,r)$.  It measures the energy of the
initial bare string, irrespective of its final state.

\subsection{Ground-state energy and overlap}
\label{sec:ground}

By Eq.~\eqref{eq:shift}, $E_0$ is the ground-state energy of $H_r$, and
Eq.~\eqref{eq:E0_integ} gives the screened energy
\begin{equation}
 E_0(r) = \frac{g^2 r}{2} - \frac{g^2 r}{2}
 + \frac{g^2}{2m_\gamma} \bigl(1-\ee^{-m_\gamma r}\bigr)
 = \frac{g^2}{2m_\gamma}\bigl(1-\ee^{-m_\gamma r}\bigr) \,.
 \label{eq:E0}
\end{equation}
The bare-string energy $g^2 r/2$ from the first integral in
Eq.~\eqref{eq:E0_integ} is canceled exactly by the charge induced by the
dynamical fermions.  Inside the string $m_\gamma\bar\phi\simeq-g$, and the
electric field $E$ is appreciable only within $\sim1/m_\gamma$ of each charge.
The difference between the first moment~\eqref{eq:first} and $E_0$ is the
oscillator energy~\eqref{eq:sumrule} stored in the bare-string state.

The overlap with this ground state follows from the large-$\tau$ limit of
Eq.~\eqref{eq:C0}, $C_\infty\to Z_0\ee^{-E_0\tau}$, where $Z_0=\ee^{-N_r}$ is
the Poisson probability that the bare-string state contains no quanta.  Since
$N_r=g^2r/(2m_\gamma)+O(1)$, the overlap is exponentially small, and
$-\ln C_\infty\simeq(g^2/2m_\gamma)(\tau+r)$ is the perimeter law of the
screened model~\cite{Gross:1995bp}.  A suppressed overlap was also observed
in the massive model and other gauge theories~\cite{Korcyl:2012ub,Gliozzi:2004cs}.
The advantage of extracting the screened energy directly from the Hamiltonian
rather than from Wilson loops was noted in Ref.~\cite{Bender:1985sm}.
At finite temperature the winding Wilson lines give the exact relation
$C_\beta(\beta,r)=\ee^{-\beta E_0(r)}$ shows that the free-energy difference
is screened, in accord with Polyakov-loop
results~\cite{Sachs:1991en,Grignani:1995cw}.

\subsection{Real-time potential and the order of limits}
\label{sec:realtime}

The real-time dynamics of charge screening in the massless model was studied
in Ref.~\cite{Iso:1990sm}.  The real part of our potential, Eq.~\eqref{eq:VM},
is temperature independent.
It interpolates between the first moment~\eqref{eq:first} at $t=0$ and $E_0$
at late times, but the approach to the screened value depends on the order
of limits.  From causality we obtain, for $0<t<r$,
\begin{equation}
 \operatorname{Re}V_M(t,r)=\frac{g^2r}{2}\cos(m_\gamma t)+B(t),
 \label{eq:lightcone}
\end{equation}
where $B(t)$ is independent of $r$.  The curvature due to screening vanishes
outside the light cone, $\partial_r^2\operatorname{Re}V_M=0$, and the
coefficient of the linear term oscillates in time.  Neither this finite-time
potential nor the first moment defines a stationary unscreened potential.

If, instead, we take $t\to\infty$ at fixed $r$ on the infinite line, the
continuum contribution to Eq.~\eqref{eq:VM} vanishes by dephasing, leaving
$E_0(r)$ (in a finite box there would be recurrences).  Because
$\dd\omega_k/\dd k=0$ at $k=0$, the one-boson density~\eqref{eq:sigma}
has an integrable $(\varepsilon-m_\gamma)^{-1/2}$ singularity at threshold,
and the oscillations decay only as a power of $t$.  The stationary-phase
approximation at $k=0$ gives, for $m_\gamma t\gg(m_\gamma r)^2$,
\begin{equation}
\begin{split}
 \operatorname{Re}V_M(t,r) &\simeq E_0(r) + \mathcal A_r(t)\cos(m_\gamma t+\tfrac\pi4)\,,\\
 \operatorname{Im}V_M(t,r)&\simeq-\coth(\tfrac{\beta m_\gamma}2)\,
 \mathcal A_r(t)\sin(m_\gamma t+\tfrac\pi4)
\end{split}
 \label{eq:dephasing}
\end{equation}
with $\mathcal A_r(t)=g^2r^2\sqrt{m_\gamma/(8\pi t)}$.  At large $r$ we have
$E_0\simeq g^2/(2m_\gamma)$, so that the relative amplitude
$\mathcal A_r(t)/E_0$ is $(m_\gamma r)^2/\sqrt{2\pi m_\gamma t}$.  The screened
value is thus approached only for $m_\gamma t\gg(m_\gamma r)^4$.  For $rm_\gamma=6$
the amplitude is still $26\%$ of $E_0$ at $m_\gamma t=3000$.  In fact, the
real-time and large-distance limits do not commute, as seen from
Eqs.~\eqref{eq:lightcone} and~\eqref{eq:dephasing}:
\begin{equation}
 \lim_{r\to\infty}\frac{\operatorname{Re}V_M(t,r)}{r}=\frac{g^2}{2}\cos(m_\gamma t)\,,
 \qquad
 \lim_{r\to\infty}\lim_{t\to\infty}\frac{\operatorname{Re}V_M(t,r)}{r}=0\,,
 \label{eq:rtlimits}
\end{equation}
The first of these expressions, obtained at fixed $t$, oscillates and has no
limit as $t\to\infty$.  The imaginary part of $V_M$, which is the only part
that depends on temperature, also vanishes as $t\to\infty$ at fixed $r$.

\section{Subtraction prescription}

We now apply the subtraction procedure used in lattice-QCD analyses to our
exact correlator.  We calculate the subtracted correlator and its spectral
function, examine what can be inferred from a Gaussian fit at finite
Euclidean times, and discuss the real-time behavior and spectral positivity.

\subsection{Exact subtraction of the excited-state contribution}
\label{sec:sub}

We subtract \emph{all} the excited-state contributions to the correlator of
the same operator at $T=0$:
\begin{align}
 C_\infty^{\high}(\tau,r)&=C_\infty(\tau,r)-Z_0(r)\ee^{-E_0(r)\tau},
 \label{eq:high}\\
 C_{\sub}(\tau,r)&=C_\beta(\tau,r)-C_\infty^{\high}(\tau,r).
 \label{eq:sub}
\end{align}
This is an idealized version of the subtraction in Ref.~\cite{Bazavov:2023dci}
that requires no fit; the superscript \emph{high} refers to the entire
excited-state contribution at zero temperature, without an energy cutoff.
In practice, the results depend on the subtraction procedure.  In quenched
lattice-QCD calculations, the screening seen in the original correlators
disappears after subtraction, and subtracting too much or too little can
bias the reconstruction~\cite{Larsen:2024wgw}.  Since we know the
contribution to be subtracted exactly, we can avoid this ambiguity and find
\begin{equation}
 C_{\sub}(\tau,r)=Z_0\ee^{-E_0\tau}
 +C_\infty(\tau,r)\bigl[\ee^{D_\beta(\tau,r)}-1\bigr] \,,
 \label{eq:subexact}
\end{equation}
where
\begin{equation}
 D_\beta(\tau,r)=\int\dd\nu_r(k)\,n_k
 [\ee^{\omega_k\tau}+\ee^{-\omega_k\tau}-2] \,.
 \label{eq:D}
\end{equation}
Note that $D_\beta(\tau,r)$ is nonnegative.  The second term in
Eq.~\eqref{eq:subexact} is the thermal correction $C_\beta-C_\infty$, which
survives even after the exact subtraction of the vacuum continuum.

The corresponding difference of spectral functions,
\begin{equation}
  \rho_{\sub} = \rho_\beta-\rho_\infty+Z_0\,\delta(\omega-E_0) \,,
  \label{eq:rhosub}
\end{equation}
still has an elastic peak at $E_0$ with weight $Z_\beta$, since the subtraction
affects only the excited-state part of $\rho_\infty$.  Its normalized first
moment takes the \emph{screened} value:
\begin{equation}
 \frac{\int\dd\omega\,\omega\,\rho_{\sub}(\omega;r)}
 {\int\dd\omega\,\rho_{\sub}(\omega;r)}
 = \frac{Z_0 E_0}{Z_0} = -\partial_\tau\ln C_{\sub}(\tau,r)\bigr|_{\tau=0}
 =E_0(r) \,.
 \label{eq:screenedmoment}
\end{equation}
This sum rule holds for a spectral function that can also take negative
values.  It does not imply that there is a dominant peak at $E_0$ or that
the effective energy at finite Euclidean time is equal to $E_0$.

\subsection{Finite Euclidean time and the order of limits}
\label{sec:limits}

Define $E_{\eff}^{X}(\tau,r)=-\partial_\tau\ln C_X(\tau,r)$ for $X=\sub$ or
$\beta$.  For the full correlator, Eqs.~\eqref{eq:Cbeta} and
\eqref{eq:sumrule} give
\begin{align}
 E_{\eff}^{\beta}(0,r)&=\frac{g^2r}{2} \,,
 &E_{\eff}^{\beta}(\beta/2,r)&=E_0(r) \,.
 \label{eq:fullends}
\end{align}
Equation~\eqref{eq:screenedmoment}, on the other hand, sets
$E_{\eff}^{\sub}(0,r)=E_0(r)$ without fixing its value inside the thermal
interval.

To see what happens at finite Euclidean time, we divide
Eq.~\eqref{eq:subexact} by $C_\beta=C_\infty\ee^{D_\beta}$.  Introducing the
ground-state fraction of the vacuum correlator,
\begin{equation}
 G_0(\tau,r) = \frac{Z_0\ee^{-E_0\tau}}{C_\infty(\tau,r)}
 =\exp\biggl[-\int\dd\nu_r(k)\,\ee^{-\omega_k\tau}\biggr] \;\in(0,1]\,,
 \label{eq:G0}
\end{equation}
we obtain the exact factorization
\begin{equation}
 C_{\sub}=C_\beta\bigl[1-(1-G_0)\,\ee^{-D_\beta}\bigr] \,.
 \label{eq:factor}
\end{equation}
The subtraction removes at most a fraction $\ee^{-D_\beta}$ of the
thermal correlator.  Since $\partial_\tau G_0>0$ and $\partial_\tau D_\beta>0$
for $\tau>0$ and $r>0$, Eq.~\eqref{eq:factor} implies
$E_{\eff}^{\sub}(\tau,r)<E_{\eff}^\beta(\tau,r)$.

Let us now take $r\to\infty$ at fixed $0<\tau<\beta/2$.  For a smooth function
$f$ for which the integral converges, the leading contribution to the
integral with the measure~\eqref{eq:nu} comes from $k=O(1/r)$:
\begin{equation}
 \int\dd\nu_r(k)f(\omega_k)
 =\lambda_r f(m_\gamma)+O(1)\,,
 \qquad
 \lambda_r=\frac{g^2r}{2m_\gamma} \,.
 \label{eq:asymp}
\end{equation}
Thus $D_\beta\simeq\lambda_rn_{\gamma}[2\cosh(m_\gamma\tau)-2]$, with
$n_{\gamma}=(\ee^{\beta m_\gamma}-1)^{-1}$, grows linearly with $r$, whereas
$G_0\simeq\exp(-\lambda_r\ee^{-m_\gamma\tau})$ falls off exponentially.  The
correction due to the subtraction is therefore exponentially small in $r$, and
Eq.~\eqref{eq:Cbeta} yields
\begin{equation}
 E_{\eff}^{\sub}(\tau,r)
 =\frac{g^2r}{2}
 \frac{\sinh[m_\gamma(\beta/2-\tau)]}{\sinh(\beta m_\gamma/2)}+O(1) \,.
 \label{eq:linear}
\end{equation}
The term linear in $r$ comes from the \emph{unsubtracted} correlator and
cannot be removed by this subtraction.

We thus find that the large-$r$ and small-$\tau$ limits do not commute:
\begin{equation}
 \lim_{r\to\infty}\frac{E_{\eff}^{\sub}(0,r)}{r}=0\,,
 \qquad
 \lim_{\tau\downarrow0}\lim_{r\to\infty}
 \frac{E_{\eff}^{\sub}(\tau,r)}{r}=\frac{g^2}{2}\,.
 \label{eq:nonuniform}
\end{equation}
The apparent discontinuity in Euclidean time at large $r$ can be understood
from the behavior in an exponentially narrow interval near $\tau=0$.
Expanding Eq.~\eqref{eq:subexact} about $\tau=0$, we find
\begin{equation}
\begin{split}
 C_{\sub}(\tau,r)&=Z_0(1-E_0\tau)
 +\bigl(\tfrac12Z_0E_0^2+A_r\bigr)\tau^2+O(\tau^3) \,,\\
 A_r&=\int\dd\nu_r\,n_k\omega_k^2\simeq\lambda_rn_{\gamma} m_\gamma^2 \,,
\end{split}
 \label{eq:layer}
\end{equation}
so that
\begin{equation}
 \partial_\tau E_{\eff}^{\sub}(\tau,r) \bigr|_{\tau=0} = -\frac{2A_r}{Z_0} \,.
 \label{eq:layerslope}
\end{equation}
Since $Z_0\simeq\ee^{-\lambda_r}$, $C_{\sub}$ starts to increase at
$\tau\simeq Z_0E_0/(2A_r)$, and $E_{\eff}^{\sub}$ reaches a minimum
$\simeq-\sqrt{A_r/Z_0}$ at
$\tau\simeq\sqrt{Z_0/A_r}\propto\ee^{-\lambda_r/2}$.
The screened first moment is thus encoded in a Euclidean-time interval
that becomes narrower than any fixed lattice spacing at large $r$.

\begin{figure}
 \centering
 \includegraphics[width=\columnwidth]{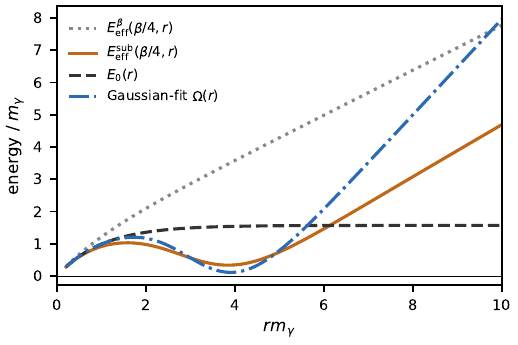}
 \caption{Exact effective energies at $\tau=\beta/4$ and the static energy
 $E_0$ for $m_\gamma=1$, $g^2=\pi$, and $\beta m_\gamma=2$.
 The dash-dotted curve gives $\Omega$ from the Gaussian fit
 $E_{\eff}^{\sub}=\Omega-\Gamma^2\tau$ over $0.5\leq\tau m_\gamma\leq0.8$.}
 \label{fig:time}
\end{figure}

Figure~\ref{fig:time} and Table~\ref{tab:example} illustrate the large-$r$
behavior at $\tau=\beta/4$.  While $E_0$ saturates, the subtracted effective
energy approaches the linear behavior of Eq.~\eqref{eq:linear}.
The subtraction becomes progressively less effective as $D_\beta$ increases,
with $D_\beta(\beta/4,r)=1$, which is reached at $rm_\gamma\simeq17$.
The fraction due to the vacuum pole (Pole fr.),
$Z_0\ee^{-E_0\tau}/C_{\sub}$, listed in Table~\ref{tab:example},
becomes negligible at large $r$, where the thermal correction dominates.

Under certain conditions a spectral peak can be related to a complex
real-time potential~\cite{Rothkopf:2010snx,Rothkopf:2011db,Burnier:2013fca}.
Following Ref.~\cite{Bazavov:2023dci}, let us assume a Gaussian peak\footnote{For
$\rho(\omega)\propto\exp[-(\omega-\Omega)^2/(2\Gamma^2)]$, the Laplace
transform over the entire real axis gives
$C(\tau)\propto\exp(-\Omega\tau+\Gamma^2\tau^2/2)$.
Taking the negative logarithmic derivative yields
$E_{\eff}(\tau)=\Omega-\Gamma^2\tau$.}
at $\Omega$ with standard deviation $\Gamma$ and fit $E_{\eff}^{\sub}(\tau)$ to
$\Omega-\Gamma^2\tau$ at $\tau m_\gamma=0.5$, $0.6$, $0.7$, and $0.8$.
The extracted $\Omega$ (dash-dotted curve in Fig.~\ref{fig:time}) grows as
$0.90\,g^2r/2$ at large $r$, although the normalized first moment is $E_0$.
The enhancement over $E_0$ is robust against modest shifts of the fit
window (Appendix~\ref{app:numerics}).
Moreover, at $rm_\gamma=20$, decreasing $\beta m_\gamma$ from $3$ to $1.6$
increases $\Omega$ by only $19\%$, but $\Gamma^2$ by a factor of $2.2$.
Both features resemble those reported in Ref.~\cite{Bazavov:2023dci}.

\begin{figure}[tb]
 \centering
 \includegraphics[width=\columnwidth]{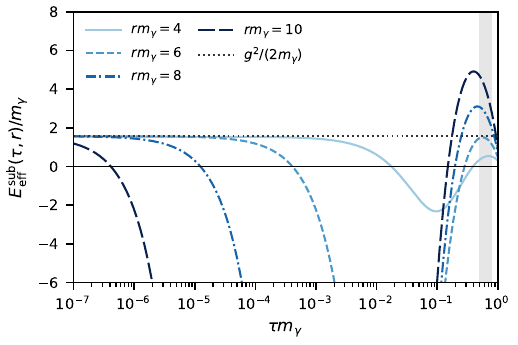}
 \caption{Exact $E_{\eff}^{\sub}(\tau,r)$ for $rm_\gamma=4$, $6$, $8$, and
 $10$ (solid, dashed, dash-dotted, and long-dashed), with parameters as in
 Fig.~\ref{fig:time}, on a logarithmic $\tau$ axis up to $\beta/2$.
 The dotted line is $g^2/(2m_\gamma)\simeq E_0$; the shaded band is the fit
 window.  The minima for $rm_\gamma\geq6$ lie below the plotting range.}
 \label{fig:tau}
\end{figure}

The reason is apparent in Fig.~\ref{fig:tau}.  A Gaussian fit extrapolates
$E_{\eff}^{\sub}$ to $\tau=0$ to determine $\Omega$.  The exact effective
energy, however, is nonmonotonic.  For $rm_\gamma\gtrsim7.5$ its maximum
lies before the fit window, and the extrapolation misses the boundary
layer altogether.  At large $r$ it yields a value close to the unsubtracted first
moment $g^2r/2$ rather than $E_0$, even though the effective energy decreases
monotonically within the fit window.

For a positive spectral function, $\partial_\tau E_{\eff}
=-(\langle\omega^2\rangle_\tau-\langle\omega\rangle_\tau^2)\leq0$,
where the averages are weighted by $\ee^{-\omega\tau}\rho(\omega)$,
and hence $E_{\eff}(\tau)\leq E_{\eff}(0)$.
Both the large-$r$ behavior in Eq.~\eqref{eq:linear} and the nonmonotonic
behavior in Fig.~\ref{fig:tau} violate spectral positivity, consistent
with the negative spectral weight in Fig.~\ref{fig:rho}.  A reconstruction
assuming a positive spectral function would therefore be inconsistent
with the exact result, even if the violation were missed within the fit
window.  On a lattice with spacing $a$, the corresponding local test
is $C(\tau+a)^2\leq C(\tau)C(\tau+2a)$ by the Cauchy--Schwarz inequality.

We can also continue the subtracted correlator to real time,
$W_{\sub}(t,r)=\int\dd\omega\,\ee^{-i\omega t}\rho_{\sub}(\omega;r)$.
The elastic peak has weight $Z_\beta$, whereas the vacuum continuum that we
subtract carries the prefactor $Z_0$.  As in Eq.~\eqref{eq:dephasing},
the late-time behavior of $V_{\sub}=i\partial_t\ln W_{\sub}$ is
\begin{equation}
\begin{split}
 \operatorname{Re}V_{\sub}&\simeq E_0
 -\Bigl(\frac{Z_0}{Z_\beta}-1\Bigr)\mathcal A_r(t)\cos(m_\gamma t+\tfrac\pi4)\,,\\
 \operatorname{Im}V_{\sub}&\simeq
 \Bigl(\frac{Z_0}{Z_\beta}-\coth\tfrac{\beta m_\gamma}{2}\Bigr)
 \mathcal A_r(t)\sin(m_\gamma t+\tfrac\pi4)\,,
\end{split}
 \label{eq:subdephasing}
\end{equation}
valid for $(Z_0/Z_\beta)\mathcal A_r(t)\ll m_\gamma$, where
$Z_0/Z_\beta=\exp(2\int\dd\nu_r\,n_k)\simeq\ee^{2\lambda_rn_\gamma}$.  The
late-time limit is still $E_0$, but the enhanced oscillations delay
screening until $m_\gamma t\gg(Z_0/Z_\beta)^2(m_\gamma r)^4$.

\begin{table}[tb]
 \centering
 \setlength{\tabcolsep}{3pt}
 \caption{Results for the parameters in Fig.~\ref{fig:time}, with energies
 in units of $m_\gamma$.  The effective energies and vacuum-pole fraction
 $Z_0\ee^{-E_0\tau}/C_{\sub}$ are evaluated at $\tau=\beta/4$, where
 Eq.~\eqref{eq:linear} gives the leading term $0.6965\,rm_\gamma$.
 The last column gives $\Omega$ from the Gaussian fit.}
 \label{tab:example}
 \begin{tabular}{rrrrrrr}
 \toprule
 $rm_\gamma$ & $E_0$ & $Z_0$ & $E_{\eff}^{\beta}$ & $E_{\eff}^{\sub}$
 & Pole fr. & $\Omega$ \\
 \midrule
 $2$  & $1.358$ & $0.222$ & $2.100$ & $0.977$ & $0.883$ & $1.17$ \\
 $6$  & $1.567$ & $5.91\times10^{-4}$ & $4.990$ & $1.468$ & $0.0354$ & $2.09$ \\
 $10$ & $1.571$ & $1.11\times10^{-6}$ & $7.778$ & $4.697$ & $3.85\times10^{-4}$ & $7.97$ \\
 $20$ & $1.571$ & $1.68\times10^{-13}$ & $14.74$ & $12.59$ & $9.1\times10^{-9}$ & $23.22$ \\
 $40$ & $1.571$ & $3.81\times10^{-27}$ & $28.67$ & $27.71$ & $1.0\times10^{-17}$ & $53.94$ \\
 \bottomrule
 \end{tabular}
\end{table}

\section{Interpretation for lattice-QCD analyses}
\label{sec:discussion}

With the same self-energy convention, the identity for the full first moment,
$\langle H_r-H_0\rangle_\beta=g^2r/2$, holds whenever the spatial Wilson line
connecting the external charges shifts the electric field by $g\chi_r$
and $\langle E\rangle_\beta=0$ by charge conjugation symmetry.
It thus holds in the massive Schwinger model as well,
irrespective of string breaking.

More generally, writing $R=C_\infty^{\high}/C_\beta$, we have
$E_{\eff}^{\sub}-E_{\eff}^{\beta}=\partial_\tau R/(1-R)$.  When both $R$
and its derivative are small, the subtraction leaves the effective
energy essentially unchanged.
In our model both contain the factor $\ee^{-D_\beta}$, even if we remove
only the vacuum weight above a cutoff.  Such a partial subtraction
preserves the leading large-$r$ behavior \eqref{eq:linear}, but not
the screened moment \eqref{eq:screenedmoment}.  We can estimate the distance
scale for the exponential suppression of $R$ by setting $D_\beta\sim1$,
which gives $r\sim m_\gamma/[g^2n_\gamma(\cosh m_\gamma\tau-1)]$.
At low temperature this scale grows as $\ee^{\beta m_\gamma}$.  The subtraction ratio and
the positivity tests discussed above can be checked directly on lattice
correlators.

The midpoint method of Ref.~\cite{Bala:2019potential} yielded a screened
potential in $(2+1)$-flavor lattice QCD~\cite{Ali:2025thermal}.
The three-parameter fit to the unsubtracted correlator reads
\begin{equation*}
 \ln C_\beta \simeq \ln A - V_{\rm re}\tau
 - \frac{\beta V_{\rm im}}{\pi}\ln\sin\frac{\pi\tau}{\beta}\,,
\end{equation*}
where $V=V_{\rm re}-iV_{\rm im}$.  In our model the midpoint method
reproduces the screened real part $V_{\rm re}=E_0(r)$ exactly, even for
$Z_\beta\ll1$.  Detailed balance makes the integral in Eq.~\eqref{eq:Cbeta}
symmetric under $\tau\to\beta-\tau$.  At $\tau=\beta/2$, the boson emission
and absorption terms cancel mode by mode in the first derivative of
$\ln C_\beta$ and add in the second.  Matching the midpoint curvature gives
\begin{equation*}
 V_{\rm im}^{\rm fit}
 = \frac{\beta}{\pi}\int\dd\nu_r(k)\,
 \frac{\omega_k^2}{\sinh(\beta\omega_k/2)}
 \simeq \frac{g^2r}{2}\frac{\beta m_\gamma}{\pi\sinh(\beta m_\gamma/2)}\,,
\end{equation*}
where we used Eq.~\eqref{eq:asymp} at large $r$.  The fitted $V_{\rm im}$
grows linearly with $r$ even though the exact imaginary part vanishes
at late times [Eq.~\eqref{eq:dephasing}].  The curvature comes from the boson continua
in Fig.~\ref{fig:rho}, while the elastic peak remains a $\delta$ function.

Although our results do not settle the question of screening in QCD, they
provide an important lesson for the interpretation of lattice data:
a peak fit over a finite Euclidean-time window after subtraction may suggest
an unscreened potential even when the underlying real-time potential is fully
screened.
Four-dimensional QCD has a different source spectrum and operator overlaps,
gluon self-interactions, and thermal broadening; we also work in the
continuum with a known vacuum pole.  A quantitative comparison with
Refs.~\cite{Bazavov:2023dci,Larsen:2024wgw} would require checking the
vacuum-pole extraction, operator matching, fit window, and assumptions
about spectral positivity, as well as the sensitivity of the extracted
peak to the subtraction.  The HotQCD effective masses generally decrease
over the measured Euclidean times~\cite{Bazavov:2023dci}; Fig.~\ref{fig:tau}
illustrates why this alone is not sufficient to establish positivity.

In a finite volume the spatial Wilson line can couple to holonomy and flux
sectors~\cite{Grignani:1995cw}.  To observe screening by dephasing, the box
must be large enough to delay recurrences until $m_\gamma t\gg(m_\gamma r)^4$.
In the massive model, charge shielding was studied analytically~\cite{Coleman:1975sm}
and string breaking using Hamiltonian matrix product states~\cite{Buyens:2015tea},
but our exact spectral analysis relies on the Gaussian massless theory.

\section{Conclusions}
\label{sec:conclusion}
The massless Schwinger model provides an exact example in which the static
and late-time energies are screened, while the first moment of the full
Wilson-line spectrum rises linearly with $r$.  An exact subtraction of the
vacuum continuum restores the screened normalized first moment, but becomes
exponentially ineffective at fixed $0<\tau<\beta/2$ and large $r$.
Consequently, the subtracted spectral function has negative contributions,
and a Gaussian fit can yield an apparently unscreened peak with weak
temperature dependence relative to its width parameter.

In real time, the approach to the screened value takes place on a time
scale growing as $r^4$, further enhanced exponentially in $r$ by the
subtraction.  These findings motivate further careful investigations into the physical
interpretation of the linear rise observed after subtraction in
lattice-QCD analyses.

\section*{Acknowledgments}
The author thanks Alexander Rothkopf and Saumen Datta for useful
discussions and Dibyendu Bala for his inspiring comments.
This work was supported in part by the Japan Society for the
Promotion of Science (JSPS) KAKENHI Grant Nos.\ 22H05118, 25K24464, and
26K00698.
During the preparation of this work the author used Claude (Anthropic) for
proofreading, checks of the consistency of equations and notation,
independent numerical cross-checks of the analytic results, and preparation
of the plotting scripts, and ChatGPT (OpenAI) for proofreading and
suggestions on the clarity of the presentation.  After using these tools, the author reviewed and
edited the content as needed and takes full responsibility for the content
of the publication.

\section*{Data availability}
No external data were used for the research described in the article.
All numerical results follow from the analytic expressions given in the
text and in the appendices.

\appendix
\section{Gaussian integrals and the first-moment sum rule}
\label{app:derivation}
In momentum space $\widetilde\chi_r(k)=(\ee^{ikr}-1)/(ik)$, with
$|\widetilde\chi_r(k)|^2=2(1-\cos kr)/k^2$.  Expanding Eq.~\eqref{eq:H}
about its shifted minimum, we obtain the mode displacement squared that
defines the measure \eqref{eq:nu}.  The static energy shift is
\begin{equation}
 E_0=\frac{g^2}{2}\int\frac{\dd k}{2\pi}
 \frac{k^2}{k^2+m_\gamma^2}|\widetilde\chi_r(k)|^2
 =g^2\int\frac{\dd k}{2\pi}
 \frac{1-\cos kr}{k^2+m_\gamma^2},
\end{equation}
which evaluates to Eq.~\eqref{eq:E0}.  We then obtain Eq.~\eqref{eq:Cbeta}
by taking the thermal trace of the displaced harmonic oscillators.  Each
momentum mode contributes independently through positive and negative
energy transfers with intensities $(1+n_k)\dd\nu_r(k)$ and $n_k\dd\nu_r(k)$,
respectively.

The energy stored in the oscillator excitations is
\begin{align}
 \int\dd\nu_r\,\omega_k
 &=g^2\int\frac{\dd k}{2\pi}
 \frac{m_\gamma^2(1-\cos kr)}{k^2(k^2+m_\gamma^2)} \notag\\
 &=g^2\int\frac{\dd k}{2\pi}(1-\cos kr)
 \left(\frac1{k^2}-\frac1{k^2+m_\gamma^2}\right)
 =\frac{g^2r}{2}-E_0.
\end{align}
Equivalently, minus the first derivative of the normalized trace at
$\tau=0$ gives the bare source term $\langle H_r-H_0\rangle_\beta=g^2r/2$.

\section{Explicit spectral function}
\label{app:spectral}
To obtain the spectral function, we first express the measure
$\dd\nu_r(k)$ in terms of the boson energy.  The one-boson spectral density
$\sigma_r(\varepsilon)=\int\dd\nu_r(k)\,\delta(\varepsilon-\omega_k)$ is
\begin{equation}
 \sigma_r(\varepsilon)=\frac{g^2m_\gamma^2}{\pi}\,
 \frac{1-\cos\bigl(r\sqrt{\varepsilon^2-m_\gamma^2}\bigr)}
 {\varepsilon^2(\varepsilon^2-m_\gamma^2)^{3/2}}\,\theta(\varepsilon-m_\gamma) \,, 
 \label{eq:sigma}
\end{equation}
whose threshold singularity $\sigma_r\propto(\varepsilon-m_\gamma)^{-1/2}$
comes from the vanishing group velocity at $k=0$.
At finite temperature both emission ($\varepsilon>0$) and absorption
($\varepsilon<0$) of a boson contribute, with the thermal weights
\begin{equation}
 s_\beta(\varepsilon)=
 \begin{cases}
 [1+n_B(\varepsilon)]\,\sigma_r(\varepsilon), & \varepsilon>m_\gamma,\\
 n_B(-\varepsilon)\,\sigma_r(-\varepsilon), & \varepsilon<-m_\gamma,\\
 0, & |\varepsilon|<m_\gamma,
 \end{cases}
\end{equation}
where $n_B(\varepsilon)=(\ee^{\beta\varepsilon}-1)^{-1}$ for $\varepsilon>0$.
Equation~\eqref{eq:Cbeta} can then be written as
\begin{equation}
 C_\beta(\tau,r)=Z_\beta\ee^{-E_0\tau}
 \exp\left[\int_{-\infty}^{\infty}\dd\varepsilon\,
 s_\beta(\varepsilon)\ee^{-\varepsilon\tau}\right] \,, 
\end{equation}
where $Z_\beta=\exp[-\int\dd\nu_r(k)(1+2n_k)]$.
Expanding the exponential and comparing with the spectral representation
\eqref{eq:rhodef}, we obtain
\begin{multline}
 \rho_\beta(\omega;r)=Z_\beta\delta(\omega-E_0)
 +Z_\beta\sum_{n=1}^{\infty}\frac{1}{n!}\\
 \times\int\prod_{i=1}^{n}\bigl[\dd\varepsilon_i\,s_\beta(\varepsilon_i)\bigr]
 \delta\left(\omega-E_0-\sum_{i=1}^{n}\varepsilon_i\right) \,, 
 \label{eq:rho}
\end{multline}
where each $\varepsilon_i$ is integrated over the entire real axis.
The first term is the elastic peak, and the $n$th term in the sum
represents $n$ independent boson emissions or absorptions, constrained
by the total energy transfer $\omega-E_0=\sum_{i=1}^n\varepsilon_i$.
In particular, the one-boson contribution is simply
$Z_\beta s_\beta(\omega-E_0)$.
Since $s_\beta(-\varepsilon)=\ee^{-\beta\varepsilon}s_\beta(\varepsilon)$,
reversing the signs of all $\varepsilon_i$ in Eq.~\eqref{eq:rho} gives the
detailed-balance relation
$\rho_\beta(E_0-\varepsilon;r)=\ee^{-\beta\varepsilon}\rho_\beta(E_0+\varepsilon;r)$.
At $T=0$ only emission remains, so below the two-boson threshold,
$\omega<E_0+2m_\gamma$, we have the closed-form expression
$\rho_\infty(\omega;r)=Z_0[\delta(\omega-E_0)+\sigma_r(\omega-E_0)]$, with
$Z_0=\ee^{-N_r}$.  At the $n$-boson emission threshold the pure-emission
contribution has prefactors $Z_\beta(1+n_\gamma)^n$ and $Z_0$ at finite and zero
temperature, respectively.  For the lowest thresholds in
Fig.~\ref{fig:rho}, $Z_0/Z_\beta>(1+n_\gamma)^n$, accounting for the
negative threshold contributions to $\rho_{\sub}$.

\section{Numerical details}
\label{app:numerics}
For Figs.~\ref{fig:time} and~\ref{fig:tau} and Table~\ref{tab:example},
we use the midpoint rule with $\Delta k=0.005m_\gamma$ and
$k_{\max}=100m_\gamma$.  The positivity test is stable when varying
$\Delta k$ between $0.0025m_\gamma$ and $0.01m_\gamma$ and
$k_{\max}$ between $80m_\gamma$ and $160m_\gamma$.
At $rm_\gamma=10$, shifting the Gaussian-fit window by
$\pm0.1/m_\gamma$ gives $\Omega/m_\gamma=6.9$--$8.8$.

For Fig.~\ref{fig:rho}, we use $k_{\max}=80m_\gamma$ with the same
$\Delta k$ and distribute the one-boson weights by linear interpolation
onto an energy grid of $32768$ points with $\Delta\omega=0.01m_\gamma$.
We evaluate the spectral functions by an inverse fast Fourier transform
of the corresponding characteristic function, without smoothing.
Both the full and subtracted spectral functions reproduce their
respective normalization and first-moment sum rules.

\bibliographystyle{elsarticle-num}
\bibliography{references}
\end{document}